\documentclass[conference]{ieeeconf}

\IEEEoverridecommandlockouts   

\usepackage[T1]{fontenc}
\usepackage[utf8]{inputenc}
\usepackage[english]{babel}
\usepackage{amsmath,amssymb,amsfonts}
\usepackage{booktabs}
\usepackage{microtype}
\usepackage{graphicx}
\usepackage{svg}
\usepackage{wrapfig}
\usepackage{multirow}
\usepackage{booktabs}
\usepackage{array}
\usepackage{comment}
\usepackage{url}
\usepackage{algorithm}
\usepackage{algpseudocode}
\usepackage[hidelinks]{hyperref}
\graphicspath{{IMG/}}

\usepackage{etoolbox}
\makeatletter
\renewcommand*{\@IEEEfigurecaptionsepspace}{\vskip 2pt\relax}
\patchcmd{\@makecaption}{.~~ }{.\nobreakspace}{}{}
\patchcmd{\@makecaption}{.~~ }{.\nobreakspace}{}{}
\makeatother
\AtEndEnvironment{figure}{\par\vspace{-4pt}}

\title{Feedback-Controlled Step-Size Damping for Lower Confidence Bound Bayesian Optimization}

\author{Daniel Seybold$^{1,2}$, Maik Pfefferkorn$^{2}$, Dirk Balzer$^{1}$, Rolf Findeisen$^{2}$
\thanks{$^{1}$Opel Automobile GmbH, a Stellantis N.V. company, Germany {\{daniel.seybold, dirk.balzer\}@stellantis.com}}%
\thanks{$^{2}$Technical University of Darmstadt, Germany {\{maik.pfefferkorn, rolf.findeisen\}@iat.tu-darmstadt.de}}%
}

\begin{document}
\setlength{\abovedisplayskip}{3pt plus 2pt minus 1pt}
\setlength{\belowdisplayskip}{\abovedisplayskip}
\setlength{\belowdisplayshortskip}{\abovedisplayskip}
\setlength{\textfloatsep}{8pt plus 2pt minus 1pt}
\setlength{\floatsep}{\textfloatsep}
\setlength{\intextsep}{\textfloatsep}

\maketitle
\thispagestyle{empty}
\pagestyle{empty}

\begin{abstract}
	
Bayesian optimization (BO) is an established approach for optimizing black-box functions, offering sample-efficient solutions for applications such as controller tuning and design optimization, where physical or simulated evaluations are costly.
Under limited evaluation budgets, acquisition functions may select distant points in consecutive iterations, spreading the few available evaluations across the domain instead of refining promising regions.
We therefore propose feedback-controlled step-size damping for lower confidence bound (LCB) BO, which retains the LCB target, but adapts the step size toward it, while leaving the exploration weight and the search domain unchanged.
A proportional-integral controller adapts the damping gain from the recent trend of the noisy observations per traveled distance, weighted by their normalized level.
The proposed method is evaluated on standard benchmark functions in varying dimensions.
Feedback regulation achieves lower mean final regret than all evaluated baselines in high-dimensional optimization tasks. At intermediate dimensions, it outperforms undamped and fixed-damping LCB, whereas its advantages are limited in low-dimensional settings.

\end{abstract}

\section{Introduction}
\label{sec:introduction}

Bayesian optimization (BO) is widely used for sequential parameter optimization in expensive black-box problems across various scientific and engineering domains, including the design of control and decision systems. 
For controller tuning, BO has been demonstrated, e.g., for aircraft~\cite{berkenkamp16,kim19}, robotics~\cite{muratore21,holzmann24}, and vehicles~\cite{zhao25,zhao26}. It has also been used to calibrate virtual environments for perception and vision-control systems~\cite{seybold26}.

\begin{figure}[!ht]
  \centering
  \includegraphics[width=\columnwidth,trim=0 4pt 0 0,clip]{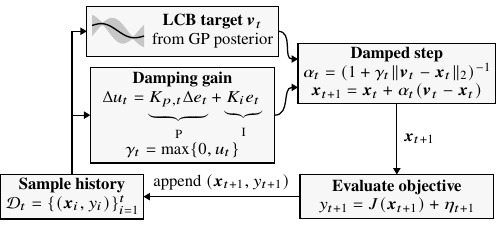}
  \caption[Feedback-controlled experiment selection]{Feedback-controlled experiment selection. In the lower confidence bound (LCB) block, the shaded band spans one posterior standard deviation on either side of the Gaussian process (GP) mean. In the damping update, the proportional term (P) responds to changes in the trend signal $e_t$, and the integral term (I) accumulates $e_t$ across evaluations. Each new observation updates both branches.}
  \label{fig:feedback-loop}
\end{figure}

In such applications, each objective evaluation may require an
expensive simulation, a complete sensor processing pipeline or a
physical experiment.
Limited evaluation budgets and noisy performance measurements
therefore motivate search methods that use each evaluation effectively.
BO addresses this setting through a probabilistic surrogate, such as a Gaussian process (GP)~\cite{rasmussen06}, and an
acquisition function that balances predicted performance and uncertainty~\cite{garnett23}. However, in the early stages of optimization, when information about the objective is still limited, widely used acquisition functions, such as the lower confidence bound (LCB) and upper confidence bound~\cite{srinivas10}, may select spatially distant evaluation points in consecutive iterations. This can lead to long steps across the search domain and expend valuable function evaluations in regions far from the unknown optimum. Such exploration may be affordable under generous budgets, but inefficient when evaluations are expensive and strictly limited. Especially in high-dimensional problems, where exhaustive exploration becomes increasingly costly, prioritizing convergence toward a promising local optimum over broad exploration may be advantageous, provided sufficient exploration is retained to avoid overly exploitative behavior. We therefore use the LCB target to set the direction of the next step and the trend in recent observations to determine how far to move toward it (Fig.~\ref{fig:feedback-loop}).

In gradient-based methods, the search direction and step size represent distinct decisions. Adaptive line searches, such as Armijo backtracking, regulate the step size using a sufficient-decrease criterion~\cite{armijo66,nocedal06}. Methods that exploit Lipschitz continuity provide another means of controlling the search by bounding how rapidly the objective can vary, thereby establishing global upper and lower bounds on function values from previous evaluations~\cite{piyavskii72,shubert72}.

This separation of search direction and step size is appealing for black-box optimization as well, where gradient information is generally unavailable~\cite{sarafian20}. Instead, promising directions must be inferred from the available observations and the surrogate model, while the step size must be determined without relying on local derivatives.
Existing BO methods address this at different levels.
On the surrogate level, Lipschitz assumptions have been combined with Bayesian surrogate models to constrain or guide candidate selection~\cite{ahmed20}, and isotropic GPs with a shared lengthscale across all dimensions enable high-dimensional BO~\cite{tang26}.
On the acquisition level, portfolios adapt the selection criterion through online allocation among competing acquisition functions~\cite{hoffman11}, while BO with movement costs explicitly accounts for the cost of changing actions~\cite{ramesh22}.
On the level of the search geometry, Trust-Region Bayesian Optimization (TuRBO) uses local surrogate models and updates the trust region according to optimization success to
concentrate evaluations within an adaptive neighborhood~\cite{eriksson19}, while subspace methods reduce the
search to selected directions or progressively expand a
low-dimensional representation~\cite{kirschner19,papenmeier22}.
These approaches primarily influence which candidate is selected or how candidate locations are assessed, rather than explicitly separating acquisition-based target selection from the regulation of the step toward that target. A step-size-limited variant of safe BO for accelerator tuning constrains successive settings to a prescribed maximum displacement~\cite{kirschner22}. Here, recent objective measurements regulate the fraction of the step toward an LCB target.

This motivates a black-box optimization strategy that separates the selection of a promising search direction from the step-size regulation, without requiring gradient information. We propose feedback-controlled step-size damping for LCB-based BO. The minimizer of the LCB acquisition function over the entire domain serves as a global LCB target, while a proportional-integral (PI) controller adjusts a damping gain that determines the fraction of the distance toward this target taken in the next optimization step. Its feedback signal combines distance-normalized change in recent observations with their mean level. Unlike approaches that restrict the acquisition domain or alter its exploration parameter, our method leaves both unchanged and thus preserves LCB's global target selection. We motivate step-size damping based on Lipschitz continuity and observation noise, showing that shorter steps limit variations in the true objective value and support finer sampling along promising directions. Finally, we evaluate the approach on benchmark problems of varying dimensionality to assess its effectiveness under limited evaluation budgets.

Using a control perspective, researchers have analyzed and designed optimization algorithms, e.g., via integral quadratic constraints~\cite{lessard16,scherer23,scherer26}, Lyapunov arguments~\cite{wilson21,diehl05}, or continuous-time limits~\cite{su16}. Examples include proportional-integral-derivative updates for gradient-based learning~\cite{an18}. 

The contributions of this article are:
\begin{enumerate}
	\item A motivation for step-size damping based on Lipschitz continuity and noise bounds.
	\item A PI-control motivated LCB damping law that separates global
	target selection from the step size.
	\item Benchmark evaluations with equal budgets in up to $50$ dimensions against undamped LCB,
	fixed damping, TuRBO, and Sobol sampling.
\end{enumerate}
The remainder of this article is structured as follows.
Section~\ref{sec:problem} states the optimization problem and motivates step-size damping using Lipschitz and noise bounds.
Section~\ref{sec:method} introduces the damping law and the PI controller that adapts the damping gain.
Section~\ref{sec:experiments} presents the benchmark evaluation, and Section~\ref{sec:conclusion} concludes the article.

\section[Problem Formulation and Main Idea]{Problem Formulation and Main Idea}
\label{sec:problem}

This section formalizes the optimization setting and the separation of target selection and step size outlined in Section~\ref{sec:introduction}.
We then use Lipschitz continuity and a noise bound to show how the step size affects what can be inferred from the next evaluation, which motivates the feedback-controlled step-size damping in Section~\ref{sec:method}.

We consider an unknown objective $J:\mathcal{X}\rightarrow\mathbb{R}$ on the normalized parameter domain $\mathcal{X}=[0,1]^{d}$, where $d$ denotes the dimension of the parameter space.
We seek
\[
	\boldsymbol{x}^\star\in
	\arg\min\limits_{\boldsymbol{x}\in\mathcal{X}}J(\boldsymbol{x})
\]
using $T$ objective evaluations, since each evaluation may require an expensive simulation or physical experiment.
Often the objective is not available in closed form or very expensive to evaluate, and its gradient cannot be evaluated.
At evaluation $t\in\{1,\ldots,T\}$, the optimizer only receives the noisy observation
\begin{equation}
	y_t=J(\boldsymbol{x}_t)+\eta_t,
	\qquad \eta_t\sim\mathcal{N}(0,\sigma_\eta^2),
	\label{eq:measurement}
\end{equation}
where the noise variables are mutually independent and independent of the information available before each evaluation.
True objective values are not accessible to the optimizer and are used only for the bounds in Section~\ref{sec:corridor} and the performance evaluation in Section~\ref{sec:experiments}.
All decisions after evaluation $t$ are based on the history $\mathcal{D}_t=\{(\boldsymbol{x}_i,y_i)\}_{i=1}^{t}$.

Following the general BO framework~\cite{garnett23}, the unknown objective is modeled by a GP surrogate~\cite{rasmussen06}, which provides a predictive mean and standard deviation for unobserved objective values conditioned on $\mathcal{D}_t$.
The GP is initialized with $n_{\mathrm{init}}$ points from a Sobol sequence~\cite{sobol67,owen97}, which count toward the total budget $T\geq n_{\mathrm{init}}$.
The remaining $T-n_{\mathrm{init}}$ evaluations are selected sequentially using the LCB acquisition function, which trades the predicted objective value against its predictive uncertainty and is defined in Section~\ref{sec:damping}.

\subsection{Separating Target Selection and Step Size}
\label{sec:approach}

\begin{figure}[!ht]
  \centering
  \includegraphics[width=\columnwidth]{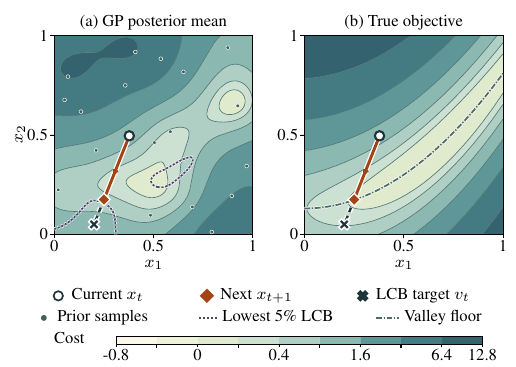}
  \caption[LCB target and damped step]{One step on a synthetic cost surface. The left panel shows the GP posterior mean. The LCB target $v_t$ minimizes $\mu_t-\beta\sigma_t$. The PI gain gives a step of about $72\,\%$ of the distance to that target. The right panel shows the true cost, which is available only for illustration.}
  \label{fig:valley-step}
\end{figure}

Conventional LCB-based BO directly evaluates the minimizer $\boldsymbol{v}_t$ of the acquisition function, which we refer to as the LCB target.
As discussed in Section~\ref{sec:introduction}, consecutive targets may lie far apart, such that a limited budget is spent on spatially dispersed evaluations.
We therefore use the LCB target only to define the search direction $\boldsymbol{v}_t-\boldsymbol{x}_t$ from the current point $\boldsymbol{x}_t$, and decide separately how far to move along this direction.
The next evaluation point $\boldsymbol{x}_{t+1}$ lies on the line segment between $\boldsymbol{x}_t$ and $\boldsymbol{v}_t$, at the fraction $\alpha_t\in(0,1]$ of the target distance, which we refer to as the adaptive step size.
For $\alpha_t=1$, the method recovers conventional LCB, whereas $\alpha_t<1$ damps the step toward the LCB target.
The step size is determined by a damping gain $\gamma_t\geq0$, which a PI controller adapts online from the recent observations in $\mathcal{D}_t$.
The acquisition function, its exploration weight, and its search domain remain unchanged.
Fig.~\ref{fig:valley-step} illustrates a full step that would cross the floor of a narrow valley. In this example, damping places the next evaluation near the valley floor.

This raises the questions of why shorter steps can be beneficial under a limited budget and noisy observations, and how the step size should be adapted when the objective is unknown.
Section~\ref{sec:corridor} addresses the first question, and Section~\ref{sec:method} the second.

\subsection{Motivation from Lipschitz and Noise Bounds}
\label{sec:corridor}

Since the optimizer only receives noisy observations, a single observation does not reveal whether a change in $y_t$ results from a change in the true objective value or from noise.
To analyze how the step length affects what can be inferred from the next evaluation, we assume that $J$ is Lipschitz continuous with constant $L>0$ in the Euclidean norm, i.e.,
\begin{equation}
	\lvert J(\boldsymbol{x}_{t+1})-J(\boldsymbol{x}_t)\rvert
	  \leq L\lVert\boldsymbol{x}_{t+1}-\boldsymbol{x}_t\rVert_2
	  \quad\forall\,\boldsymbol{x}_t,\boldsymbol{x}_{t+1}\in\mathcal{X}.
	\label{eq:lipschitz}
\end{equation}
Neither $L$ nor $\sigma_\eta$ is required by the proposed method, as both serve only to motivate step-size damping.
Combining~\eqref{eq:measurement} and~\eqref{eq:lipschitz} gives, for $1\leq t\leq T-1$,
\begin{equation}
	\lvert y_{t+1}-y_t\rvert
	   \leq L\lVert\boldsymbol{x}_{t+1}-\boldsymbol{x}_t\rVert_2
		  +\lvert\eta_{t+1}-\eta_t\rvert.
	\label{eq:noisy_difference}
\end{equation}
The change between consecutive observations thus consists of a displacement contribution, which depends on the step length, and a noise contribution, which does not.
To translate~\eqref{eq:noisy_difference} into a bound on the true objective value at the next evaluation point, we first bound the noise over the evaluation budget.

\subsubsection{Noise Bound for a Finite Evaluation Budget}
Fix a failure probability $\delta\in(0,1)$.
For the Gaussian noise model in~\eqref{eq:measurement}, the threshold
\begin{equation*}
	q_{T,\delta}=\sigma_\eta\sqrt{2\ln(2T/\delta)}
\end{equation*}
satisfies $\mathbb{P}(\lvert\eta_t\rvert>q_{T,\delta})\leq\delta/T$ by the Gaussian tail bound
\begin{equation*}
	\mathbb{P}\!\left(\lvert\eta_t\rvert>q_{T,\delta}\right)
	\leq
	2\exp\!\left(-\frac{q_{T,\delta}^2}{2\sigma_\eta^2}\right).
\end{equation*}
A union bound over the $T$ evaluations yields
\begin{equation}
	\mathbb{P}\!\left(\max\limits_{1\leq t\leq T}\lvert\eta_t\rvert
	\leq q_{T,\delta}\right)\geq1-\delta.
	\label{eq:simultaneous_noise_bound}
\end{equation}
This bound also holds for adaptively selected evaluation points because each noise realization is independent of the preceding information.
On this event, every observation localizes the corresponding true objective value within
$y_t-q_{T,\delta}\leq J(\boldsymbol{x}_t)\leq y_t+q_{T,\delta}$, over the entire budget.

\subsubsection{Objective Corridor as a Function of the Step}
\begin{figure}[tbp]
	\centering
	\includegraphics[width=\columnwidth]{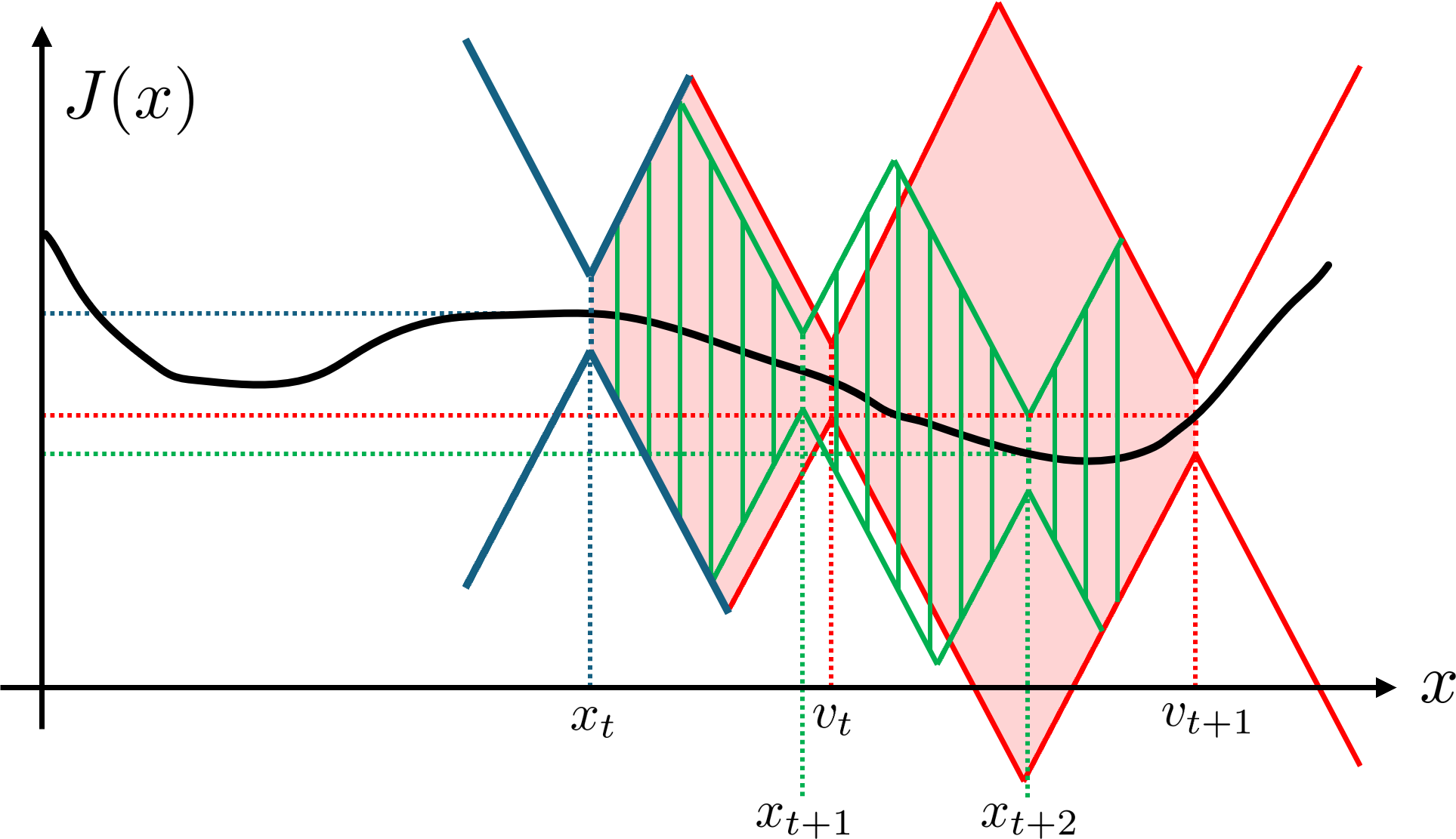}
	\caption{Motivation for step-size damping: From the current point $\boldsymbol{x}_{t}$ (blue), LCB selects the target $\boldsymbol{v}_t$ (red), while positive damping evaluates an intermediate point $\boldsymbol{x}_{t+1}$. The black curve represents the unknown true objective. For the same Lipschitz constant and noise allowance, standard LCB yields the wider red uncertainty corridor, whereas step-size damping yields the narrower green corridor. Intermediate evaluations provide finer local sampling along the LCB direction and can thereby reduce uncertainty around the objective.}
	\label{fig:motivation}
\end{figure}

Lipschitz continuity propagates this interval from the current point to the next evaluation point.
On the event in~\eqref{eq:simultaneous_noise_bound}, we define the lower and upper bounds
\begin{equation*}
	\begin{aligned}
		\underline J_{t+1}
		&=y_t-q_{T,\delta}
		  -L\lVert\boldsymbol{x}_{t+1}-\boldsymbol{x}_t\rVert_2,\\
		\overline J_{t+1}
		&=y_t+q_{T,\delta}
		  +L\lVert\boldsymbol{x}_{t+1}-\boldsymbol{x}_t\rVert_2,
	\end{aligned}
\end{equation*}
which, by~\eqref{eq:lipschitz} and the noise bound, satisfy $\underline J_{t+1}\leq J(\boldsymbol{x}_{t+1})\leq\overline J_{t+1}$ for all $1\leq t\leq T-1$.
We refer to $[\underline J_{t+1},\overline J_{t+1}]$ as the objective corridor.
It contains all true objective values at $\boldsymbol{x}_{t+1}$ that are consistent with the current observation $y_t$.
Its width
\begin{equation}
	W_{t+1}=\overline J_{t+1}-\underline J_{t+1}
	=2q_{T,\delta}
	 +2L\lVert\boldsymbol{x}_{t+1}-\boldsymbol{x}_t\rVert_2
	\label{eq:corridor_width}
\end{equation}
consists of a constant noise contribution and a displacement contribution that grows linearly with the step length.
Fig.~\ref{fig:motivation} illustrates the corridor for an undamped and a damped step toward the same LCB target.

\subsubsection{Implications for the Step Length}
The corridor width reveals a tradeoff in the choice of the step length.
For a long step toward a distant LCB target, the displacement contribution dominates~\eqref{eq:corridor_width}.
The next observation is then only weakly constrained by the current one, the true objective value may deteriorate by up to $L\lVert\boldsymbol{x}_{t+1}-\boldsymbol{x}_t\rVert_2$, and the evaluation effectively acts as an exploratory sample far from the current point.
Shortening the step along the same direction limits this potential deterioration and places the next evaluation where the current observation remains informative.
Consecutive evaluations then sample the promising direction more finely, which favors convergence toward a local optimum within a limited budget.
Conversely, if the displacement contribution becomes small compared to the noise contribution $2q_{T,\delta}$, the change between consecutive observations in~\eqref{eq:noisy_difference} is dominated by noise, and further evaluations provide little information about the local trend of the objective.
A suitable step length therefore depends on the local variation of the objective relative to the noise level, which changes during the optimization.

However, the corridor neither guarantees improvement nor certifies that $\boldsymbol{v}_t-\boldsymbol{x}_t$ is a descent direction. It only limits how much the true objective value can change per step.
Moreover, $L$ and $\sigma_\eta$ are generally unknown in black-box optimization, such that a suitable step length cannot be computed from~\eqref{eq:corridor_width} directly.
This motivates adapting the step size online from the observations rather than fixing it in advance, which is the role of the feedback-controlled damping introduced in Section~\ref{sec:method}.

\section{Feedback-Controlled Step-Size Damping}
\label{sec:method}

Section~\ref{sec:problem} showed that the step length along the LCB direction trades potential deterioration of the true objective value against noise-dominated observations, and that a suitable step length cannot be computed from the unknown quantities $L$ and $\sigma_\eta$.
This section introduces the proposed method in two steps.
Section~\ref{sec:damping} defines a damping law that determines the adaptive step size $\alpha_t$ toward the LCB target from the target distance and the damping gain $\gamma_t$.
Section~\ref{sec:controller} then introduces the discrete PI controller that adapts $\gamma_t$ online from the recent observations.
Each iteration thus consists of target selection, step-size damping, and function evaluation, while the controller updates the damping gain between consecutive evaluations, as summarized in Algorithm~\ref{alg:adaptive_bo}.

\subsection{Target Selection and Step-Size Damping}
\label{sec:damping}

The search direction is provided by the LCB acquisition function.
After evaluation $t\geq n_{\mathrm{init}}$, the GP conditioned on $\mathcal{D}_t$ provides the predictive mean $\mu_t$ and standard deviation $\sigma_t$.
For a fixed exploration weight $\beta\geq0$, the LCB criterion
\begin{equation*}
    \operatorname{LCB}_t(\boldsymbol{x})
       =\mu_t(\boldsymbol{x})-\beta\sigma_t(\boldsymbol{x})
\end{equation*}
favors points with a low predicted objective value or a high predictive uncertainty.
Its minimizer
\begin{equation}
    \boldsymbol{v}_t\in
    \arg\min\limits_{\boldsymbol{x}\in\mathcal{X}}
       \operatorname{LCB}_t(\boldsymbol{x})
	\label{eq:lcb_candidate}
\end{equation}
is the LCB target that conventional LCB-based BO evaluates next.
Since~\eqref{eq:lcb_candidate} is minimized over the entire domain, the LCB target retains the global exploration of LCB, but may lie far from the current point $\boldsymbol{x}_t$.
As outlined in Section~\ref{sec:approach}, $\boldsymbol{v}_t-\boldsymbol{x}_t$ only defines the search direction, and the step size along this direction is determined separately.

With the target distance
\begin{equation*}
    r_t=\lVert\boldsymbol{v}_t-\boldsymbol{x}_t\rVert_2,
\end{equation*}
we define the damped update
\begin{equation}
    \boldsymbol{x}_{t+1}
       =\boldsymbol{x}_t+\alpha_t(\boldsymbol{v}_t-\boldsymbol{x}_t)
	\label{eq:damped_update}
\end{equation}
with the adaptive step size
\begin{equation}
    \alpha_t=\frac{1}{1+\gamma_t r_t},
    \qquad \gamma_t\geq0.
	\label{eq:alpha}
\end{equation}
The damping gain $\gamma_t$ determines how strongly the step toward the LCB target is shortened.
For $\gamma_t=0$, the step size is $\alpha_t=1$ and the method recovers conventional LCB, whereas $\gamma_t>0$ yields an intermediate point between $\boldsymbol{x}_t$ and $\boldsymbol{v}_t$.
Since $\alpha_t\in(0,1]$ for all $\gamma_t\geq0$, the update~\eqref{eq:damped_update} is a convex combination of $\boldsymbol{x}_t$ and $\boldsymbol{v}_t$, such that every evaluation point remains in $\mathcal{X}$.

The dependence of $\alpha_t$ on the target distance determines how the damping acts on near and distant targets.
The resulting step length
\begin{equation}
    \lVert\boldsymbol{x}_{t+1}-\boldsymbol{x}_t\rVert_2
       =\frac{r_t}{1+\gamma_t r_t}
	\label{eq:damped_step_length}
\end{equation}
increases with $r_t$, but remains below $1/\gamma_t$ for $\gamma_t>0$.
Steps toward nearby targets with $\gamma_t r_t\ll1$ are thus almost undamped, whereas steps toward distant targets are shortened most strongly.
The damping law therefore primarily limits long steps between consecutive evaluations, while local refinements remain almost unaffected.

Inserting~\eqref{eq:damped_step_length} into the Lipschitz condition~\eqref{eq:lipschitz} connects the damping gain to the bounds of Section~\ref{sec:corridor}.
The change in the true objective value per step satisfies
\begin{equation}
    \lvert J(\boldsymbol{x}_{t+1})-J(\boldsymbol{x}_t)\rvert
       \leq L\frac{r_t}{1+\gamma_t r_t},
	\label{eq:lipschitz_damped}
\end{equation}
which reduces to the undamped bound $Lr_t$ for $\gamma_t=0$.
For $\gamma_t>0$, the change is bounded independently of the target distance by
\begin{equation}
    \lvert J(\boldsymbol{x}_{t+1})-J(\boldsymbol{x}_t)\rvert
       <\frac{L}{\gamma_t}.
	\label{eq:objective_bound}
\end{equation}
Correspondingly, the corridor width~\eqref{eq:corridor_width} becomes
\begin{equation*}
	W_{t+1}=2q_{T,\delta}+\frac{2Lr_t}{1+\gamma_t r_t}.
\end{equation*}
Increasing $\gamma_t$ reduces the displacement contribution, while the noise contribution $2q_{T,\delta}$ remains unchanged, as illustrated in Fig.~\ref{fig:motivation}.
A large $\gamma_t$ limits the potential deterioration per step and favors fine sampling along the LCB direction, but renders consecutive observations increasingly noise-dominated.
A small $\gamma_t$ approaches the global exploration of conventional LCB.
Neither bound determines whether the true objective value improves.
Since the appropriate tradeoff depends on the unknown $L$ and $\sigma_\eta$ and changes during the optimization, $\gamma_t$ is adapted from the observations, as described next.

\subsection[Adaptive Control]{Adaptive Control}
\label{sec:controller}

Since the appropriate damping changes during the optimization, a fixed damping gain may become unsuitable as the search progresses.
We therefore adapt $\gamma_t$ by feedback from the recent observations, increasing the damping when they deteriorate along the traveled path and reducing it when they consistently improve, thereby permitting larger steps toward the LCB target.
This direction of adaptation resembles the trust-region update of TuRBO~\cite{eriksson19}, which shrinks the trust region after repeated failures and expands it after repeated improvements.
In contrast to TuRBO, the acquisition domain remains unchanged, and only the step toward the LCB target is adapted.
The feedback loop consists of two components.
A performance signal $e_t$ condenses the recent observations into a scalar measure of this trend and a discrete PI controller maps $e_t$ to the damping gain $\gamma_t$.
The controller operates with a sampling period of one evaluation.
After observing $y_t$, it determines $\gamma_t$ from the history $\mathcal{D}_t$, which sets $\alpha_t$ in~\eqref{eq:alpha} and thus the next evaluation point $\boldsymbol{x}_{t+1}$.

\subsubsection{Performance Signal}
\label{sec:signal}
The performance signal should indicate whether recent steps led to better or worse observations, and how far these observations are from the best one found so far.
To make the signal independent of the scale of the objective, we normalize all observations available at evaluation $t$ with the extrema of the full history $\mathcal{D}_t$,
\[
	y_t^\star=\min\limits_{1\leq i\leq t}y_i,
	\qquad y_t^{\max}=\max\limits_{1\leq i\leq t}y_i,
\]
as
\begin{equation}
    z_{t,i}=\frac{y_i-y_t^\star}{y_t^{\max}-y_t^\star},
    \qquad 1\leq i\leq t.
	\label{eq:normalized_observed_objective}
\end{equation}
The normalized observations satisfy $z_{t,i}\in[0,1]$, where $z_{t,i}=0$ corresponds to the best and $z_{t,i}=1$ to the worst observation so far.
If all observations coincide, we set $z_{t,i}=0$.

We estimate the trend over a sliding window of the $w$ most recent observations with indices $\mathcal{I}_t=\{t-w+1,\ldots,t\}$, where the window size $2\leq w\leq n_{\mathrm{init}}$ is a design parameter.
Since $w\leq n_{\mathrm{init}}$, the first window consists of Sobol observations, such that the signal is available immediately after initialization.
The evaluation points within the window are generally separated by different distances.
To relate the change in observations to the distance traveled, in analogy to~\eqref{eq:noisy_difference}, we assign each observation in the window the cumulative path coordinate
\begin{equation}
	p_{t,i}=
	\begin{cases}
		0, & i=t-w+1,\\
		\sum\limits_{k=t-w+2}^{i}
		\lVert\boldsymbol{x}_k-\boldsymbol{x}_{k-1}\rVert_2, & i>t-w+1,
	\end{cases}
	\label{eq:path_coordinate}
\end{equation}
which measures the distance traveled since the first point in the window.
With the window means
\[
    \bar p_t=\frac{1}{w}\sum\limits_{i\in\mathcal{I}_t}p_{t,i},
    \qquad
    \bar z_t=\frac{1}{w}\sum\limits_{i\in\mathcal{I}_t}z_{t,i}
\]
of the path coordinates and the normalized observations, we define the trend as the least-squares slope
\begin{equation}
	s_t =
	\frac{
		\sum\limits_{i\in\mathcal{I}_t}
		(p_{t,i}-\bar{p}_t)(z_{t,i}-\bar{z}_t)}
	{
		\sum\limits_{i\in\mathcal{I}_t}
		(p_{t,i}-\bar{p}_t)^2
	}
	\label{eq:slope}
\end{equation}
and set $s_t=0$ if all path coordinates coincide.
The slope $s_t$ estimates the change in the normalized observation per unit distance traveled along the recent trajectory.
A positive $s_t$ indicates that the observations have deteriorated along the recently traveled path, whereas a negative $s_t$ indicates an improvement.
Since $s_t$ is an empirical trend along the realized trajectory, it is not a spatial derivative of $J$.

We define the performance signal as
\begin{equation}
	e_t = c\,s_t \bar z_t,
	\label{eq:error}
\end{equation}
where $c>0$ is a fixed scaling factor.
In~\eqref{eq:error}, the slope $s_t$ determines the sign of the signal, and the window mean $\bar z_t$ weights its magnitude.
If the window lies far from the best observation, i.e., $\bar z_t$ is close to one, the trend is passed on almost unattenuated.
A deteriorating trend yields a positive signal that increases the damping, while an improving trend yields a negative signal that reduces the damping.
Near the best observation, i.e., $\bar z_t$ is close to zero, the optimizer refines the most promising region found so far, which may, however, contain only a local optimum.
The signal then remains small regardless of the slope, since differences between observations become small relative to the noise, making the estimated trend unreliable, cf. Section~\ref{sec:corridor}.
The controller therefore reacts only weakly and largely retains the current damping gain, such that the local refinement continues.
Logarithmic, exponential, and polynomial weightings of $\bar z_t$ were explored in preliminary experiments, and the linear weighting provided the most consistent behavior.
The signal is only computed after initialization, since the Sobol points are fixed in advance and are not damped.

\subsubsection{Discrete PI Regulation}
\label{sec:pi}
The PI controller converts the performance signal into the damping gain.
Its proportional part reacts to changes of the signal, while its integral part accumulates persistent trends.
We use the incremental form
\begin{equation}
	u_t
	   =u_{t-1}+K_{p,t}\Delta e_t+K_i e_{t}
	\label{eq:gamma_update}
\end{equation}
with the controller state $u_t$, the signal change $\Delta e_t=e_t-e_{t-1}$, and the integral gain $K_i>0$.
The proportional gain
\begin{equation}
	K_{p,t}=\begin{cases}
		K_p^\uparrow,&\Delta e_t>0,\\
		K_p^\downarrow,&\Delta e_t\leq0,
	\end{cases}
	\label{eq:proportional_gain}
\end{equation}
is asymmetric with $K_p^\uparrow>K_p^\downarrow>0$, such that an increasing signal raises the damping faster than a decreasing signal lowers it.
The controller thus shortens the steps quickly once the observations begin to deteriorate, but relaxes the damping more cautiously.
This asymmetry was determined in preliminary experiments.

Since~\eqref{eq:alpha} requires a nonnegative damping gain, but persistent negative signals could drive $u_t$ below zero, we project the controller state as
\begin{equation*}
	\gamma_t=\max\{0,u_t\}.
\end{equation*}

Since the incremental form~\eqref{eq:gamma_update} requires a previous controller state, we initialize $u_t=u_{\mathrm{init}}\geq0$ and $e_t=0$ for $1\leq t<n_{\mathrm{init}}$.
No damping is applied during this phase.
The first update takes place after the $n_{\mathrm{init}}$-th observation and yields the damping gain $\gamma_{n_{\mathrm{init}}}$ for the step to $\boldsymbol{x}_{n_{\mathrm{init}}+1}$.
The gains $K_p^\uparrow$, $K_p^\downarrow$, and $K_i$, the scaling factor $c$, the window size $w$, and the initial state $u_{\mathrm{init}}$ are fixed design parameters, listed in Table~\ref{tab:experimental_parameters}.
A derivative term was omitted due to inconsistent benefits in preliminary experiments.

Algorithm~\ref{alg:adaptive_bo} summarizes the method.
After the Sobol initialization, each iteration $t=n_{\mathrm{init}},\ldots,T-1$ selects the LCB target, updates the damping gain from $\mathcal{D}_t$, and evaluates the damped point $\boldsymbol{x}_{t+1}$.

\begin{algorithm}[!tbp]
	\caption{Feedback-Controlled LCB Step-Size Damping}
	\label{alg:adaptive_bo}
	\begin{algorithmic}[1]
		\Require Budget $T\geq n_{\mathrm{init}}$, $2\leq w\leq n_{\mathrm{init}}$, initial controller state $u_{\mathrm{init}}\geq0$, settings in Table~\ref{tab:experimental_parameters}
		\State Select $\boldsymbol{x}_1,\ldots,\boldsymbol{x}_{n_{\mathrm{init}}}\in\mathcal{X}$ from a Sobol sequence
		\For{$t=1,\ldots,n_{\mathrm{init}}$}
			\State Observe $y_t$ at $\boldsymbol{x}_t$ using~\eqref{eq:measurement}
			\State $\mathcal{D}_t\gets\{(\boldsymbol{x}_i,y_i)\}_{i=1}^{t}$
			\If{$t<n_{\mathrm{init}}$}
				\State $u_t\gets u_{\mathrm{init}}$, $e_t\gets0$
			\EndIf
		\EndFor
		\State Perform feedback-controlled LCB optimization
		\For{$t=n_{\mathrm{init}},\ldots,T-1$}
			\State Fit GP using $\mathcal{D}_t$
			\State $\boldsymbol{v}_t \in \arg\min\limits_{\boldsymbol{x}\in\mathcal{X}}\operatorname{LCB}_t(\boldsymbol{x})$
			\State Normalize observations using~\eqref{eq:normalized_observed_objective}
			\State Compute $\bar z_t$ and $s_t$ using~\eqref{eq:path_coordinate}-\eqref{eq:slope}
			\State $e_t\gets c\,s_t\bar z_t$, $\Delta e_t\gets e_t-e_{t-1}$
			\State Select $K_{p,t}$ using~\eqref{eq:proportional_gain}
			\State $u_t\gets u_{t-1}+K_{p,t}\Delta e_t+K_i e_t$
			\State $\gamma_t\gets\max\{0,u_t\}$
			\State $\alpha_t\gets(1+\gamma_t \lVert\boldsymbol{v}_t-\boldsymbol{x}_t\rVert_2)^{-1}$
			\State $\boldsymbol{x}_{t+1}\gets\boldsymbol{x}_t+\alpha_t(\boldsymbol{v}_t-\boldsymbol{x}_t)$
			\State Observe $y_{t+1}$ at $\boldsymbol{x}_{t+1}$ using~\eqref{eq:measurement}
			\State $\mathcal{D}_{t+1}\gets\mathcal{D}_t\cup\{(\boldsymbol{x}_{t+1},y_{t+1})\}$
		\EndFor
		\State \Return point with the best observation $y_T^\star$
	\end{algorithmic}
\end{algorithm}

\begin{table}[!tbp]
	\centering
	\caption{Benchmark and controller settings.}
	\label{tab:experimental_parameters}
	\small
	\begin{tabular}{lll}
		\hline
		Parameter & Symbol & Value \\
		\hline
		Dimension & $d$ & $7,12,17,24,50$ \\
		Search domain & $\mathcal{X}$ & $[0,1]^d$ \\
		Total evaluation budget & $T$ & $80$ \\
		Sobol initialization budget & $n_{\mathrm{init}}$ & $20$ \\
		Noise standard deviation & $\sigma_\eta$ & $0.007$ \\
		LCB exploration weight & $\beta$ & $2.3$ \\
		Fixed damping gain & $\gamma_{\mathrm{fix}}$ & $0.15$ \\
		Initial controller state & $u_{\mathrm{init}}$ & $0.15$ \\
		Window size & $w$ & $10$ \\
		Upper proportional gain & $K_p^\uparrow$ & $1.7$ \\
		Lower proportional gain & $K_p^\downarrow$ & $0.7$ \\
		Integral gain & $K_i$ & $0.07$ \\
		Signal scaling factor & $c$ & $40$ \\
		\hline
	\end{tabular}
\end{table}

\section[Simulation Setup and Evaluation]{Simulation Setup and Evaluation}
\label{sec:experiments}

We evaluate feedback-controlled step-size damping on nine standard
benchmark functions and a constructed Lipschitz function.
The experiments assess whether adapting the damping gain improves
the final optimization performance compared with undamped LCB, fixed
damping, and TuRBO under a limited evaluation budget, and how these
comparisons change as the dimension of the search space increases.

\subsection[Benchmarks]{Benchmarks}

The standard benchmarks Rosenbrock, Ackley, Levy, Rastrigin, Sphere,
Dixon-Price, Bent Cigar, Alpine-1, and Salomon cover convex landscapes,
multiple minima, poor conditioning, and narrow valleys~\cite{jamil13,surjanovic13}.
They are primarily designed to expose specific difficulties for optimizers
rather than to represent a particular application.
We therefore complement them with a constructed multimodal Lipschitz
function, which is directly inspired by the Real2Sim camera calibration
problem in~\cite{seybold26} and serves as a synthetic proxy for
this application.
In contrast to the real calibration objective, the constructed function
can be scaled to arbitrary dimensions and is Lipschitz continuous by
construction, consistent with the assumption in Section~\ref{sec:corridor}.
It is defined as
$J_{\mathrm{Lip}}(\boldsymbol{x})
	=\min_{j\in\{1,2,3\}}
	\left(\|\boldsymbol{x}-\boldsymbol{a}_j\|_2+h_j\right)$,
where the entries of the three centers $\boldsymbol{a}_j$ are drawn independently from $\mathcal{U}(0.1,0.9)$ for each dimension.
The offsets are set to
$(h_1,h_2,h_3)=\Delta_{\mathrm c}(0,0.2,0.4)$,
where $\Delta_{\mathrm c}=\min_{1\leq j<k\leq3}\|\boldsymbol{a}_j-\boldsymbol{a}_k\|_2$
is the minimum pairwise distance between the centers.
The function is $1$-Lipschitz continuous in the Euclidean norm, with global
minimum $J^\star=0$ at $\boldsymbol{a}_1$ and two additional local
minima at $\boldsymbol{a}_2$ and $\boldsymbol{a}_3$.

Each function is tested in dimensions
$d\in\{7,12,17,24,50\}$ on the normalized search domain
$\mathcal{X}=[0,1]^d$.
For each function, dimension, and method, ten runs are performed with
a total budget of $T=80$ objective evaluations per run.
The optimizer receives noisy observations according to
\eqref{eq:measurement}, with $\sigma_\eta=0.007$.
Our benchmark uses $n_{\mathrm{init}}=20$ Sobol evaluations for
initialization, followed by $60$ evaluations selected by each method.
The first PI update is performed after the final initialization
evaluation and determines the step to $\boldsymbol{x}_{21}$.

\subsection{Compared Methods and Controller Settings}

The comparison includes undamped BO using LCB,
LCB with fixed step-size damping (LCB-D), the proposed damping with PI controller feedback
(LCB-D-PI), TuRBO, and Sobol sampling.
The three LCB variants use the same exploration weight $\beta=2.3$
and differ only in the step size toward the
LCB target.
LCB-D applies the damping law~\eqref{eq:alpha} with the constant gain
$\gamma_t=\gamma_{\mathrm{fix}}=0.15$, which equals the initial
controller state of LCB-D-PI, such that both variants differ only by
the feedback adaptation.
Sobol sampling provides the reference for the reported regret ratios.
The benchmark and PI controller settings are summarized in
Table~\ref{tab:experimental_parameters}. Controller parameters were selected in preliminary experiments and subsequently kept fixed for all benchmark functions and dimensions.
The window size $w=10$ balances, similar to a moving-average filter, the noise sensitivity of the
estimated trend $s_t$ against the lag of the controller response, such that
the performance signal neither follows individual noisy observations nor
reacts too slowly to changes in the trend.

The LCB variants use GP regression implemented with
scikit-learn~\cite{pedregosa11}.
LCB targets are selected by minimizing LCB over a randomly
sampled candidate pool in $[0,1]^d$, after which the damping law
determines the step toward the LCB target.
TuRBO is implemented using BoTorch~\cite{balandat20}, with a single
trust region and posterior
Thompson sampling for candidate selection within the adaptive trust
region~\cite{eriksson19}.
Both implementations use Mat\'ern-$5/2$ covariance kernels with
automatic relevance determination.
Experiments are conducted on an Intel Core i5-13600H CPU and an
NVIDIA RTX A1000 Laptop GPU with 6\,GB of memory.

\subsection{Performance Metrics}

Performance is evaluated using the true objective values at the sampled
points, rather than the noisy observations used by the optimizer.
For run $i$, the final best-so-far simple regret is
\begin{equation}
	r^{(i)}=\min_{1\leq t\leq T}J(\boldsymbol{x}_t^{(i)})-J^\star,
	\qquad J^\star=\min_{\boldsymbol{x}\in\mathcal{X}}J(\boldsymbol{x}).
	\label{eq:final_simple_regret}
\end{equation}
For each method and function-dimension pair, the mean regret and
sample standard deviation across $N=10$ runs are computed as
\begin{equation*}
	\bar r=\frac{1}{N}\sum_{i=1}^{N}r^{(i)},
	\qquad
	s=\sqrt{\frac{1}{N-1}\sum_{i=1}^{N}(r^{(i)}-\bar r)^2}.
\end{equation*}
Table~\ref{tab:benchmark} reports the mean regret ratio $R$ and the coefficient of variation $CV$,
\begin{equation*}
	R=\frac{\bar r}{\bar r_{\mathrm{Sobol}}},
	\qquad
	CV=\frac{s}{\bar r},
\end{equation*}
where $\bar r_{\mathrm{Sobol}}$ is the mean final regret of Sobol
sampling for the same function and dimension.
Thus, $R<1$ indicates a lower mean regret than Sobol sampling, whereas
$R>1$ indicates a higher mean regret, with smaller values being preferable.
The $CV$ relates the dispersion across runs to
the method's own mean regret.
It therefore becomes large when the mean regret is small, even if the
absolute dispersion across runs is small, and should be interpreted with
caution, particularly for entries with small $R$.
Entries of Table~\ref{tab:benchmark} are displayed as $R$ ($CV$), with the lowest $R$ among the four
methods other than Sobol in each row highlighted in bold.

\subsection{Results and Discussion}

Table~\ref{tab:benchmark} shows that LCB-D-PI achieves $R<1$ in all
50 function-dimension settings and thus consistently outperforms Sobol
sampling.
In contrast, undamped LCB exceeds the Sobol regret on nine of ten
functions from $d=17$ onward, which is consistent with the inefficiency
of long steps in higher dimensions discussed in
Section~\ref{sec:introduction}.
Fixed damping reduces this effect. From $d=12$ onward, LCB-D-PI
achieves lower mean regret than both LCB and LCB-D on every tested
function, indicating a clear benefit from feedback adaptation beyond
fixed damping.

The comparison with TuRBO depends on the dimension.
At $d=7$, TuRBO achieves lower mean regret than LCB-D-PI on eight of
the ten functions.
At $d=12$ and $d=17$, both methods perform comparably, with LCB-D-PI
achieving lower mean regret on six and five of the ten functions, respectively.
At $d=24$ and $d=50$, LCB-D-PI achieves the lowest mean regret of all
methods on all ten functions.
At $d=50$, its mean regret is between $16\,\%$ and $53\,\%$ lower than
that of TuRBO, and less than half on Rosenbrock and Dixon-Price.
These results show a clear trend in favor of feedback-controlled damping
as the dimension increases, although ten runs per setting do not permit
claims of statistical significance.

\begin{figure}[!tbp]
	\centering
	\includegraphics[width=\columnwidth]{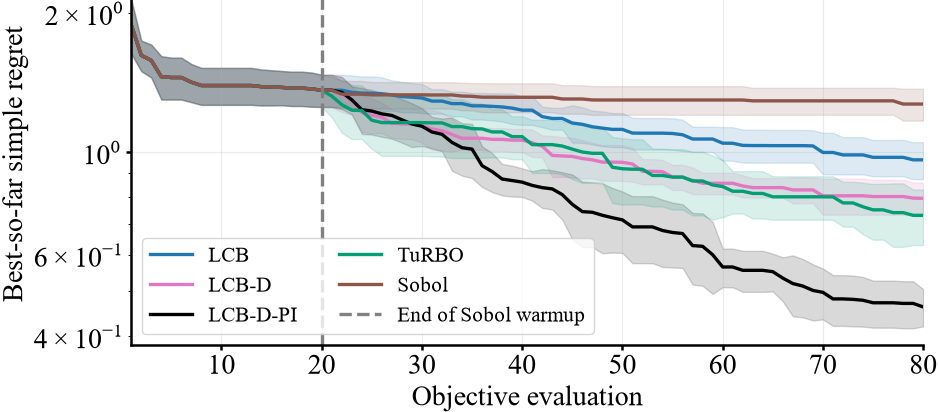}
	\caption{Evolution of best-so-far simple regret computed from true
		objective values for the constructed Lipschitz function in $d=24$,
		a synthetic proxy for the Real2Sim calibration problem
		in~\cite{seybold26}.
		The final regret at $T=80$ is defined in
		\eqref{eq:final_simple_regret}.
		The dashed line marks the end of Sobol initialization after
		20 evaluations.}
	\label{fig:regret}
\end{figure}

Fig.~\ref{fig:regret} illustrates the optimization progress for the
constructed Lipschitz function in $d=24$.
Within the budget of $T=80$ objective evaluations, LCB-D-PI shows
the fastest overall reduction in best-so-far simple regret and
achieves the lowest final regret among the compared methods.

\begin{table}[!tbp]
	\centering
	\caption{Final simple regret over ten runs ($T=80$)}
	\label{tab:benchmark}
	
	\scriptsize
	\setlength{\tabcolsep}{1.5pt}
	\renewcommand{\arraystretch}{1.0}
	
	\begin{tabular*}{\columnwidth}{@{\extracolsep{\fill}}lcrrrr@{}}
		\toprule
		Function & $d$
		& \multicolumn{1}{c}{LCB}
		& \multicolumn{1}{c}{LCB-D}
		& \multicolumn{1}{c}{LCB-D-PI}
		& \multicolumn{1}{c}{TuRBO} \\
		\midrule
		
		\multirow{5}{*}{Lipschitz}
		& 7 & 0.322 (0.185) & 0.314 (0.165) & 0.214 (0.211) & \textbf{0.110} (0.552) \\
		& 12 & 0.548 (0.165) & 0.462 (0.156) & \textbf{0.307} (0.161) & 0.325 (0.352) \\
		& 17 & 0.742 (0.123) & 0.619 (0.105) & \textbf{0.378} (0.153) & 0.521 (0.245) \\
		& 24 & 0.757 (0.092) & 0.625 (0.080) & \textbf{0.364} (0.093) & 0.574 (0.137) \\
		& 50 & 0.872 (0.056) & 0.720 (0.069) & \textbf{0.571} (0.095) & 0.677 (0.079) \\
		\specialrule{0.3pt}{1pt}{1pt}
		\multirow{5}{*}{Rosenbrock}
		& 7 & 0.216 (0.456) & 0.407 (0.701) & 0.366 (0.760) & \textbf{0.157} (0.630) \\
		& 12 & 0.951 (0.499) & 0.786 (0.293) & \textbf{0.191} (0.409) & 0.219 (1.410) \\
		& 17 & 1.098 (0.253) & 0.658 (0.300) & \textbf{0.258} (0.285) & 0.342 (0.512) \\
		& 24 & 1.168 (0.110) & 0.634 (0.199) & \textbf{0.300} (0.240) & 0.490 (0.337) \\
		& 50 & 1.056 (0.157) & 0.565 (0.095) & \textbf{0.250} (0.164) & 0.531 (0.128) \\
		\specialrule{0.3pt}{1pt}{1pt}
		\multirow{5}{*}{Ackley}
		& 7 & 0.469 (0.183) & 0.447 (0.205) & 0.731 (0.288) & \textbf{0.348} (0.758) \\
		& 12 & 0.909 (0.093) & 0.998 (0.072) & 0.765 (0.113) & \textbf{0.700} (0.122) \\
		& 17 & 1.062 (0.040) & 0.983 (0.053) & 0.822 (0.087) & \textbf{0.817} (0.112) \\
		& 24 & 1.070 (0.019) & 0.955 (0.051) & \textbf{0.794} (0.067) & 0.881 (0.078) \\
		& 50 & 1.007 (0.040) & 0.894 (0.029) & \textbf{0.724} (0.045) & 0.860 (0.028) \\
		\specialrule{0.3pt}{1pt}{1pt}
		\multirow{5}{*}{Levy}
		& 7 & \textbf{0.202} (0.854) & 0.662 (0.699) & 0.298 (0.865) & 0.392 (0.553) \\
		& 12 & 1.001 (0.318) & 1.112 (0.197) & \textbf{0.302} (0.334) & 0.381 (0.552) \\
		& 17 & 1.285 (0.164) & 1.066 (0.127) & \textbf{0.381} (0.317) & 0.636 (0.326) \\
		& 24 & 1.134 (0.202) & 0.841 (0.186) & \textbf{0.377} (0.283) & 0.601 (0.236) \\
		& 50 & 1.051 (0.117) & 0.682 (0.135) & \textbf{0.346} (0.217) & 0.671 (0.135) \\
		\specialrule{0.3pt}{1pt}{1pt}
		\multirow{5}{*}{Rastrigin}
		& 7 & \textbf{0.852} (0.270) & 1.095 (0.167) & 0.945 (0.168) & 0.881 (0.270) \\
		& 12 & 1.039 (0.105) & 1.017 (0.074) & 0.740 (0.112) & \textbf{0.729} (0.159) \\
		& 17 & 1.103 (0.049) & 1.012 (0.087) & \textbf{0.760} (0.080) & 0.938 (0.090) \\
		& 24 & 1.080 (0.064) & 0.971 (0.054) & \textbf{0.765} (0.045) & 0.921 (0.055) \\
		& 50 & 1.036 (0.030) & 0.869 (0.049) & \textbf{0.677} (0.039) & 0.820 (0.070) \\
		\specialrule{0.3pt}{1pt}{1pt}
		\multirow{5}{*}{Sphere}
		& 7 & 0.100 (0.294) & 0.094 (0.294) & 0.021 (0.639) & \textbf{0.008} (0.817) \\
		& 12 & 0.415 (0.243) & 0.356 (0.141) & \textbf{0.055} (0.298) & 0.091 (0.950) \\
		& 17 & 1.212 (0.124) & 1.013 (0.182) & 0.369 (0.534) & \textbf{0.335} (0.358) \\
		& 24 & 1.148 (0.075) & 0.915 (0.123) & \textbf{0.383} (0.174) & 0.548 (0.207) \\
		& 50 & 1.054 (0.097) & 0.740 (0.054) & \textbf{0.401} (0.080) & 0.662 (0.139) \\
		\specialrule{0.3pt}{1pt}{1pt}
		\multirow{5}{*}{Dixon-Price}
		& 7 & 0.027 (0.683) & \textbf{0.020} (0.550) & 0.034 (1.199) & 0.021 (1.056) \\
		& 12 & 0.227 (0.889) & 0.646 (1.008) & 0.081 (0.538) & \textbf{0.045} (0.895) \\
		& 17 & 1.235 (0.397) & 1.028 (0.314) & 0.183 (0.579) & \textbf{0.129} (0.534) \\
		& 24 & 1.435 (0.135) & 0.767 (0.213) & \textbf{0.210} (0.714) & 0.441 (0.423) \\
		& 50 & 1.058 (0.221) & 0.503 (0.093) & \textbf{0.209} (0.342) & 0.449 (0.207) \\
		\specialrule{0.3pt}{1pt}{1pt}
		\multirow{5}{*}{Bent Cigar}
		& 7 & 0.086 (0.301) & 0.077 (0.244) & 0.022 (0.600) & \textbf{0.006} (0.526) \\
		& 12 & 0.371 (0.129) & 0.441 (0.717) & \textbf{0.055} (0.433) & 0.087 (0.864) \\
		& 17 & 1.226 (0.152) & 1.020 (0.157) & 0.343 (0.259) & \textbf{0.311} (0.453) \\
		& 24 & 1.133 (0.062) & 0.905 (0.146) & \textbf{0.358} (0.200) & 0.497 (0.295) \\
		& 50 & 1.058 (0.095) & 0.723 (0.068) & \textbf{0.374} (0.156) & 0.612 (0.118) \\
		\specialrule{0.3pt}{1pt}{1pt}
		\multirow{5}{*}{Alpine-1}
		& 7 & 1.181 (0.217) & 1.098 (0.218) & 0.777 (0.364) & \textbf{0.735} (0.522) \\
		& 12 & 1.027 (0.090) & 0.998 (0.121) & \textbf{0.575} (0.227) & 0.751 (0.215) \\
		& 17 & 1.119 (0.070) & 1.078 (0.108) & \textbf{0.635} (0.130) & 0.891 (0.178) \\
		& 24 & 1.108 (0.067) & 1.035 (0.073) & \textbf{0.571} (0.100) & 0.849 (0.180) \\
		& 50 & 1.082 (0.063) & 0.912 (0.048) & \textbf{0.540} (0.075) & 0.777 (0.119) \\
		\specialrule{0.3pt}{1pt}{1pt}
		\multirow{5}{*}{Salomon}
		& 7 & 0.375 (0.135) & 0.352 (0.166) & \textbf{0.297} (0.599) & 0.327 (0.601) \\
		& 12 & 0.778 (0.199) & 0.793 (0.177) & 0.679 (0.206) & \textbf{0.405} (0.277) \\
		& 17 & 1.122 (0.047) & 1.005 (0.081) & 0.678 (0.140) & \textbf{0.666} (0.222) \\
		& 24 & 1.049 (0.043) & 0.950 (0.026) & \textbf{0.636} (0.130) & 0.816 (0.086) \\
		& 50 & 1.035 (0.053) & 0.854 (0.019) & \textbf{0.607} (0.056) & 0.816 (0.057) \\
		\bottomrule
	\end{tabular*}
\end{table}

\section{Conclusion}
\label{sec:conclusion}

In BO with a limited evaluation
budget and noisy observations, the LCB acquisition function may
select distant targets in consecutive iterations.
The challenge is to decide how far to move toward such a target in the next evaluation.
We proposed feedback-controlled step-size damping, which retains the global LCB
target to define the search direction and adapts the step size toward it
with a PI controller driven by the recent trend of the observations.
The resulting step determines where the objective is sampled next. The new observation then informs both the next LCB target and the PI update of the damping gain.
Lipschitz and noise bounds motivated this separation by showing that the
step size trades potential deterioration of the true objective value
against noise-dominated observations.

In the benchmark study,
LCB-D-PI achieved lower mean best-sampled regret than undamped LCB and fixed
damping on all functions at intermediate and higher dimensions, and lower mean regret
than TuRBO on all functions at the highest dimensions tested.
Adapting the step size from recent noisy
observations can improve on constant damping while retaining global
target selection.
The benefit is most pronounced in higher dimensions, whereas TuRBO
performs better in the lowest tested dimension.

The current controller relies on fixed design parameters selected in
preliminary experiments, and guarantees of convergence and stability of
the feedback loop are not yet available.
Future work will therefore investigate online adaptation of the
controller gains, window size, and signal scaling to reduce manual
tuning, as well as a stability analysis of the feedback loop.
We will also extend the damping law to allow amplification.

\bibliographystyle{IEEEtran}
\bibliography{paper_lcb_control}

\end{document}